\documentclass[11pt,letterpaper]{article}
\usepackage[hmargin=0.95in,top=0.79in,bottom=0.84in]{geometry}
\usepackage{amsmath,amssymb,amsthm}
\usepackage{microtype}
\usepackage[hidelinks,hyperfootnotes=false]{hyperref}
\hypersetup{
  pdftitle={Recognizing k-factor-critical graphs in polynomial time},
  pdfauthor={Hongliang Lu, Yuyang Nan, Feihong Yuan}
}
\newtheorem{theorem}{Theorem}
\newtheorem{lemma}[theorem]{Lemma}
\newcommand{\D}{\mathcal D}
\newcommand{\F}{\mathcal F}
\newcommand{\X}{\mathcal X}
\newcommand{\contact}[1]{School of Mathematics and Statistics,
  Xi'an Jiaotong University, Xi'an, China
  (\href{mailto:#1}{\texttt{#1}}).}
\makeatletter
\renewcommand{\@maketitle}{%
  \begingroup
    \centering
    \vspace*{1pt}
    {\LARGE \@title\par}
    \vspace{0.7em}
    {\large \@author\par}
    \vspace{1.5em}
  \endgroup}
\makeatother

\title{Recognizing $k$-factor-critical graphs in polynomial time}
\author{Hongliang Lu\thanks{\contact{luhongliang215@sina.com}} \qquad
        Yuyang Nan\thanks{\contact{nanyuyang@stu.xjtu.edu.cn}} \qquad
        Feihong Yuan\thanks{\contact{fhyuan1@gmail.com}}}
\date{}

\begin{document}
\maketitle

\begin{abstract}
We give a deterministic $O(n^7)$-time algorithm to decide whether deleting any $k$ vertices of an $n$-vertex graph leaves a perfect matching, with $k$ part of the input. If the property fails, the algorithm returns a deletion set witnessing failure. We handle two-component obstructions by testing the parity of minimum separations. For larger obstructions, a count along disjoint paths reduces the search to subpaths and maximum matchings in auxiliary graphs.
\end{abstract}

\medskip
\section{Introduction}
Let $G=(V,E)$ be a finite simple graph of order $n$. For $S\subseteq V$, write $G-S=G[V\setminus S]$. Following the terminology of Favaron~\cite{F}, we call $G$ \emph{$k$-factor-critical} if $G-S$ has a perfect matching for every $k$-element set $S\subseteq V$. We allow $k=n$ and regard the empty matching as perfect in the empty graph. A $1$-factor-critical graph is called \emph{factor-critical}.

For fixed $k$, one can test all $\binom nk$ deletions in polynomial time. For $k$ near $n/2$, this requires exponentially many tests. Lou and Qin~\cite[p.~9872]{L} discuss the algorithmic question for even $k$ in terms of alternating paths. We give a uniform algorithm for all $k$.

\begin{theorem}\label{main}
Given $G$ and $0\le k\le n$, one can decide deterministically in $O(n^7)$ time whether $G$ is $k$-factor-critical. If it is not, the algorithm returns a set $S$ of size $k$ such that $G-S$ has no perfect matching.
\end{theorem}

A \emph{witness} is a $k$-set $S$ for which $G-S$ has no perfect matching. Our approach is to find a component of $G-T$ for an unknown set $T$ whose every $k$-subset is a witness. When $G-T$ has two components, we use the parity of minimum separations. With three or more components, we count the components met by a family of disjoint paths. The count leads to two short lists of candidate components, one obtained from subpaths and the other from maximum matchings.

\section{From witnesses to components}
Write $\nu(H)$ for the matching number of $H$ and $o(H)$ for its number of odd components. We identify components with their vertex sets and write $N_G(C)$ for the vertices outside $C$ adjacent to a vertex of $C$. If $n-k$ is odd, any $k$-set is a witness. For $k=n$ the property holds, and for $k=0$ we test whether $2\nu(G)=n$. Assume henceforth that $1\le k\le n-2$ and $n-k$ is even.

\begin{lemma}\label{target}
A witness exists if and only if some $T\subseteq V$ satisfies
\begin{equation}\label{viol}
 |T|\ge k,\qquad o(G-T)\ge |T|-k+2.
\end{equation}
Every $k$-subset of such a $T$ is a witness. If $T$ is inclusion-maximal subject to~\eqref{viol}, every component of $G-T$ is factor-critical.
\end{lemma}
\begin{proof}
The first assertion is the usual Tutte condition for $k$-factor-criticality~\cite{F}. Indeed, given a witness $S$, Tutte's theorem~\cite{T} gives $U\subseteq V\setminus S$ with $o(G-S-U)>|U|$. The two sides have the same parity, so $T=S\cup U$ satisfies~\eqref{viol}. Conversely, for any $k$-subset $S$ of $T$, the set $T\setminus S$ violates Tutte's condition in $G-S$.

Now let $T$ be inclusion-maximal. Moving one vertex of an even component into $T$ would increase the odd component count by at least one, preserving~\eqref{viol}. If an odd component $C$ is not factor-critical, choose $v\in C$ such that $G[C]-v$ has no perfect matching. As above, some $U\subseteq C\setminus\{v\}$ satisfies $o(G[C]-v-U)\ge |U|+2$. Adding $U\cup\{v\}$ to $T$ replaces one odd component by at least $|U|+2$ odd components, again preserving~\eqref{viol}. Both extensions contradict maximality.
\end{proof}

Suppose $G$ is $k$-connected and a witness exists. Choose $T$ as in Lemma~\ref{target}, inclusion-maximal, and let $C_1,\ldots,C_q$ be the components of $G-T$. Since $q\ge2$, each $N_G(C_i)$ separates $C_i$ from another component. Thus
\begin{equation}\label{nbr}
 N_G(C_i)\subseteq T,\qquad |N_G(C_i)|\ge k .
\end{equation}
This observation motivates the following test, which is valid on any input graph.

\paragraph{Component test.}
Given a nonempty $C\subseteq V$, skip it if $|N_G(C)|<k$. Otherwise let $S$ consist of the first $k$ vertices of $N_G(C)$ in a fixed order. Return $S$ if $2\nu(G-S)<n-k$. By~\eqref{nbr} and Lemma~\ref{target}, the test succeeds for every $C_i$. It never returns a false witness, even when $C$ is unrelated to $T$.

\section{Two algorithmic tools}
\subsection{Minimum separations of prescribed parity}
An $x,y$-\emph{separation} is a partition $(A,X,B)$ of $V$ with $x\in A$, $y\in B$ and no edge between $A$ and $B$. Its order is $|X|$. Write $\lambda$ for the minimum order for the current pair. When $q=2$ in Section~2, \eqref{viol} forces $|T|=k$. For $x\in C_1$ and $y\in C_2$, the separation $(C_1,T,C_2)$ is then minimum and both sides have odd order. An arbitrary minimum separation need not have this parity.

\begin{lemma}\label{parity}
For nonadjacent $x,y$, one can find a minimum separation and $\lambda$ internally vertex-disjoint $x,y$-paths in $O(n^3)$ time. Within the same bound one can decide whether a minimum separation with $|A|$ odd exists and produce one if it does.
\end{lemma}
\begin{proof}
Keep $x,y$ as source and sink. Split every other vertex $v$ into $v^-,v^+$ and add $v^-\to v^+$ of capacity one and $v^+\to v^-$ of capacity $n+1$. For each edge $uv$ add $u^+\to v^-$ and $v^+\to u^-$ of capacity $n+1$, identifying both copies of each terminal with that terminal.

A separation yields a cut of capacity $|X|$ by putting both copies of each vertex in $A$ and only the negative copy of each vertex in $X$ on the source side. In particular the minimum capacity is at most $n-2$. Thus no large arc leaves a minimum source side $U$. The reverse split arcs ensure that $v^+\in U$ implies $v^-\in U$. Vertices with both copies, just the negative copy, or neither copy in $U$ form $A,X,B$, respectively. The edge arcs forbid edges between $A$ and $B$, and the capacity is $|X|$. Assign weight one to each terminal and each internal positive copy, and zero elsewhere. Then $w(U)=|A|$.

Fix an integral maximum flow. By the residual description of minimum cuts~\cite{P}, a set containing $x$ but not $y$ is a minimum source side precisely when no residual arc leaves it. Indeed, the total outgoing residual capacity equals the cut capacity minus the flow value. Let $F$ be the nodes reachable from $x$ and $B_0$ those that can reach $y$ in the residual network. These sets are disjoint. Every minimum source side contains $F$, avoids $B_0$, and is a union of strongly connected components.

Call the remaining strongly connected components free. An odd-weight minimum source side exists exactly when $w(F)$ is odd or some free component has odd weight. Necessity follows by additivity. For sufficiency start with $F$ and append free components in reverse topological order of their condensation. No free component has an arc to $B_0$, and all its free successors have already been added. Each prefix therefore gives a minimum cut. If $w(F)$ is even, the first odd-weight addition gives the required cut.

The network has $O(n^2)$ arcs. Starting from zero flow, the integral augmenting-path algorithm takes at most $n-2$ augmentations, each costing $O(n^2)$ time. The residual searches take $O(n^2)$ time. Extract simple source-to-sink paths from positive flow, subtracting one unit along each until the value is zero. A simple path cannot use a reverse split arc since it can enter $v^+$ only from $v^-$. The unit arcs ensure internal disjointness. Extraction takes $O(n^3)$ time in total.
\end{proof}

\subsection{Recovering a factor-critical component}
For a graph $K$, let
\[
 \D(K)=\{v\in V(K):\nu(K-v)=\nu(K)\}.
\]
These are precisely the vertices left uncovered by at least one maximum matching of $K$.
The following lemma allows us to find a component of $K-B$ without knowing $B$, provided that sufficiently many factor-critical components survive the deletion.

\begin{lemma}\label{recover}
Let $B\subseteq V(K)$ and let $\F$ be a family of factor-critical components of $K-B$. If $|\F|>|B|$, then some member of $\F$ is a component of $K[\D(K)]$.
\end{lemma}
\begin{proof}
Form a bipartite graph with parts $\F$ and $B$, joining $C$ to the vertices of $B$ that have a neighbor in $C$. Since $|\F|>|B|$, choose an inclusion-minimal nonempty subfamily $\X$ with fewer neighbors than members, and let $W$ be its neighborhood. For each $C_0\in\X$, every subfamily of $\X\setminus\{C_0\}$ satisfies Hall's condition. Hence Hall's theorem~\cite{H} matches $\X\setminus\{C_0\}$ into $W$. Since $|W|<|\X|$, this matching covers $W$.

Every matching of $K$ has at most $|W|$ edges incident with $W$. Thus
\begin{equation}\label{bound}
 \nu(K)\le |W|+\nu(K-W).
\end{equation}
Choose any $C_0\in\X$ and any $v\in C_0$. Realize the Hall matching by edges of $K$ from $W$ to the paired components. In each paired component match all vertices except the endpoint of its chosen edge. In $C_0$ match all vertices except $v$. These internal matchings are maximum in their respective components by odd order and factor-criticality. Each member of $\X$ is a component of $K-W$, since all its external neighbors in $K$ belong to $W$. Taking maximum matchings in the remaining components of $K-W$ now attains~\eqref{bound} and leaves $v$ exposed.

Thus every vertex in the chosen components belongs to $\D(K)$. A matching missing any vertex of $W$ falls short of~\eqref{bound} by at least one edge. Hence $W\cap\D(K)=\varnothing$, and each chosen component remains a component of $K[\D(K)]$.
\end{proof}

\section{The algorithm and its analysis}
After handling the boundary cases in Section~2, process each unordered nonadjacent pair $x,y$ once. Use a fixed vertex order to resolve ties. Stop as soon as a witness is returned.

\begin{enumerate}
\item \textbf{Separations.} Apply Lemma~\ref{parity}. If $\lambda<k$, extend the separator of a minimum separation to a $(k-1)$-set avoiding $x,y$. The remaining graph is disconnected and has odd order. Choose an odd component and delete one more vertex outside it. Return the $k$ deleted vertices. If $\lambda=k$ and a minimum separation $(A,X,B)$ with $|A|$ odd exists, return $X$.
\item \textbf{Subpaths.} Take $k$ of the paths from Lemma~\ref{parity}, say $P_1,\ldots,P_k$, and put $P=\bigcup_{i=1}^k V(P_i)$. For each $i=1,\ldots,k$ and each nonempty subpath $Q$ of $P_i-\{x,y\}$, including singletons, let $I=V(Q)$. Test the component containing $I$ in $G-(P\setminus I)$.
\item \textbf{Maximum matchings.} For $Z=\varnothing$ and for each singleton $Z\subseteq V\setminus P$, put $K=G-(P\cup Z)$. Test every component of $K[\D(K)]$.
\end{enumerate}
Both tests use neighborhoods in $G$. If all pairs are exhausted, report that $G$ is $k$-factor-critical.

\begin{proof}[Proof of Theorem~\ref{main}]
In step~1 the extra deletion preserves an odd component when $\lambda<k$. When $\lambda=k$ and $|A|$ is odd, $|B|=n-k-|A|$ is also odd and no edge joins the two sides. Both outputs are therefore witnesses. Steps~2 and~3 verify their outputs directly.

Conversely, suppose a witness exists. If some set of fewer than $k$ vertices disconnects $G$, two vertices in different remaining components form a nonadjacent pair with $\lambda<k$. Hence the algorithm succeeds at or before this pair. We may now assume $G$ is $k$-connected. Choose $T$ and $C_1,\ldots,C_q$ as in Section~2 and consider $x\in C_1$, $y\in C_2$. For $q=2$, step~1 succeeds by Section~3.1.

Suppose $q\ge3$. Put $R=T\setminus P$ and let $h$ count the components of $G-T$ disjoint from $P$. We claim that
\begin{equation}\label{count}
 h\ge |R|.
\end{equation}
On $P_i$, mark the vertices in $T$ and let $r_i$ be their number. Each path has at least one mark. Before its first mark it lies in $C_1$ and after its last in $C_2$. Between consecutive marks there are $r_i-1$ open intervals, counting empty ones. Each nonempty interval lies in one component. Thus the $q-2-h$ components among $C_3,\ldots,C_q$ met by the paths require distinct intervals. Since no marked vertex is shared,~\eqref{viol} gives
\[
 q-2-h\le\sum_i(r_i-1)=|T|-|R|-k\le q-2-|R|.
\]

\emph{Case 1: $h=0$.}
Then $R=\varnothing$ and both inequalities are equalities. There are exactly $q-2$ intervals for the $q-2$ distinct components $C_3,\ldots,C_q$. Each interval is therefore nonempty and each of these components occupies exactly one interval. In particular, $I=C_3\cap P$ is the vertex set of a subpath of some $P_i$. Since $x\in C_1$ and $y\in C_2$, this subpath avoids both endpoints and is examined in step~2. The set $P\setminus I$ contains $T$ and avoids $C_3$, so the component containing $I$ is exactly $C_3$.

\emph{Case 2: $h>0$.}
If $R=\varnothing$, take $Z=\varnothing$. Otherwise take any singleton $Z\subseteq R$. Step~3 tries this choice. For $K=G-(P\cup Z)$ and $B=R\setminus Z$, we have
\[
 K-B=G-(P\cup T),\qquad |B|<h
\]
by~\eqref{count} and $h>0$. The $h$ components missed by the paths are still components of $K-B$, and all are factor-critical by Lemma~\ref{target}. Lemma~\ref{recover} puts at least one of them among the components tested in step~3.

In either case the component test succeeds by~\eqref{nbr}. The sets $T,R$ and the counts $q,h$ are used only in the proof.

\smallskip\noindent\emph{Running time.}
Use a cubic-time general matching algorithm~\cite{G}. For each pair we compute the flow and paths in $O(n^3)$ time. The paths have at most $n-2$ internal vertices in total, so step~2 examines $O(n^2)$ subpaths. Each requires $O(n^2)$ time for the component and neighborhood searches and at most one matching computation. This costs $O(n^5)$ time in total. For each of $O(n)$ choices of $Z$, computing $\D(K)$ takes at most $n+1$ matching computations and testing its induced components takes at most $n$ more. This also costs $O(n^5)$ time per pair. Summing over $O(n^2)$ pairs proves the $O(n^7)$ bound.
\end{proof}

\clearpage
\section*{Usage of AI tools}
The proofs presented in this paper were developed by ChatGPT. The authors assume full responsibility for the manuscript, including the correctness of all proofs.

\end{document}